# Programmable Quantum Dot Laser Ising Machine with Compute–Source Integration

**Hongyan Yu[1,#], Zhican Zhou[1,#], Xuhao Wu[1,#], Ying Shi[1], Xiangpeng Ou[1], Zichun Lin[1], Aleksandr Movsisian[1], and Yating Wan[1,*]**

[1]Integrated Photonics Lab, Computer, Electrical and Mathematical Sciences and Engineering, King Abdullah University of Science and Technology (KAUST), Thuwal, 23955, Saudi Arabia

[#]These authors contributed equally to this work

[*]Corresponding author, yating.wan@kaust.edu.sa

## Abstract

Photonic Ising machines promise accelerated combinatorial optimization, but scaling commonly depends on bulky nonlinear optics, long fiber cavities, or cascaded modulators that impede dense integration. Here, we demonstrate an on-chip optoelectronic photonic Ising machine that leverages the intrinsic light-current (*LI*) nonlinearity of a quantum-dot (QD) laser for spin activation, with an integrated photodetector enabling direct intensity readout. The nonlinear transformation is physically implemented by the laser and combined with gradient-descent-inspired noise injection to reduce trapping in local minima. Using this platform, we solve fully connected instances up to 300 spins (90,000 couplings) and sparse instances up to 22,500 spins (> 110,000 couplings), and achieve max-cut solution qualities of 98.45% (G22, 2,000 spins) and 99.85% (G67, 10,000 spins) of best-known values. Beyond standard benchmarks, we formulate and solve a five-path programmable photonic routing problem on a 10-input, 10-output mesh and demonstrate $5 \times 32$ Gbit $s^{-1}$ NRZ transmission with <0.58 dB path-to-path loss variation and <0.64 dB SNR penalty. The laser-detector nonlinear core occupies only ~0.25 $mm^2$. By exploiting the intrinsic *LI* characteristics of a semiconductor laser as the computing nonlinearity, we merge the nonlinear core and light source into a single monolithically integrated device. This provides a compact route to scalable photonic Ising optimization, while simultaneously serving as an on-chip optical source for seamless integration with photonic integrated circuits (PICs).

# Introduction

Worldwide data generation is projected to exceed 290 zettabytes by 2027[1], making real-time routing and combinatorial optimization increasingly constrained by time, energy, and data movement in conventional von Neumann architectures[2]. Many non-deterministic polynomial-time hard (NP-hard) problems can be mapped onto an Ising model[3,4], such that solving the optimization reduces to searching for the ground state. Photonic Ising machines (PIMs) are attractive for this task because optical carriers enable parallel signal propagation at high bandwidth, while device nonlinearities enable spin evolution[5-7].

Prior PIM platforms mainly fall into three classes. Degenerate optical parametric oscillators (OPOs) use nonlinear crystals and feedback control (often via Mach-Zehnder modulators, MZMs), and have demonstrated fully connected spin networks up to 10,000 nodes in kilometer-scale fiber cavities[8-11]. Spatial light modulator (SLM) platforms encode spins and coupling matrices in free-space 4f systems, typically requiring camera detection and electronic-in-the-loop iterative updates[12-14]. Optoelectronic oscillator (OEO) approaches combining MZMs, photodetectors, semiconductor optical amplifiers, and digital signal processing have scaled from 100 to >40,000 spins for sparse connectivity, but rely on cascaded optical components and off-chip conditioning[15-19]. In all cases, scaling is accompanied by increased system footprint and block count, including external cavities, discrete nonlinear elements, or free-space projection optics. Consequently, these bulky standalone systems suffer from operational instability and limited compatibility with other photonic integrated circuit (PIC)-based applications.

Here, we propose a monolithic III-V quantum dot (QD) platform that integrates QD lasers with waveguide photodetectors (PDs) on a single chip[20] and leverages the intrinsic light-current (*LI*) transfer characteristic of the laser as the spin activation function. In this architecture, the nonlinear computing core and the optical source are co-located: QD laser outputs are routed directly to on-chip PDs, removing the need for second-order nonlinear crystals, long fiber cavities, and (in the core loop) external electro-optic modulators used for nonlinear activation. The demonstrated laser-PD computing core occupies only ~0.25 $mm^2$, enabling compact integration. The QD laser platform is selected owing to its proven thermal stability and high immunity to optical feedback, which have been validated in isolator-free high-speed optical communication systems[21,22]. Therefore, the demonstrated architecture mitigates the sensitivity to environmental perturbations inherent in previous complex PIM implementations. More importantly, the demonstrated QD lasers have two output ports: one is connected to on-chip PDs for spin-state readout, while the other can be coupled to programmable PICs. The QD lasers thus serve a dual role: their nonlinear response enables Ising computation, while their optical output provides the light source for the programmable PICs. To the best of our knowledge, this is the first architecture to unify an Ising computing engine with a photonic-network light source, enabling “light” to solve optical-network optimization problems.

We exploit the linear and saturation regimes of the QD laser *LI* characteristic to implement nonlinear spin dynamics at 1 GHz. Using this mechanism, we solve fully connected Ising instances up to 300 spins (90,000 couplings) and sparse instances up to 22,500 spins (>110,000 couplings). In this work, we perform number partitioning on 300 numbers using a fully connected Ising encoding, reaching the ground state on a single chip. For max-cut on arbitrary graphs, we experimentally achieve 98.45% of the best-known value on G22 (2,000 spins) and 99.85% on G67 (10,000 spins). We further demonstrate parallel spin evolution with a 4-spin benchmark using four coupled QD laser-PD units, where each spin is represented by an individual laser-PD element. Beyond benchmark graphs, we apply the same framework to real-world applications such as optical routing problems. This problem exhibits frustrated energy landscapes with a combinatorially growing number of local minima, posing a major challenge for Ising machines in finding the ground state. We implement a 5×5 wavelength routing system with 50 MZMs and support 160 Gbit $s^{-1}$ (5×32 Gbit $s^{-1}$) NRZ transmission. The four ports associated with each 2×2 MZM unit are mapped to binary decision variables that define the Ising formulation for path planning. The optical routing problem is successfully solved by the on-chip QD laser-PD unit, yielding 100% accuracy. The same laser is then operated under DC bias to supply the optical carrier for the downstream routing network. This dual functionality unifies optimization and light generation within a single laser, directly linking Ising computation to its deployment in a photonic communication system.

# Principle and Architecture

The Ising machine can be described as minimizing the energy of an Ising model through a combination of spin states $\sigma$ ($\sigma_i \in \pm 1$), defined by the Hamiltonian

$$H = -\frac{1}{2}\sum_{i,j} J_{ij}\,\sigma_i\sigma_j \tag{1}$$

where $J_{ij}$ is the coupling coefficient between the $i$-th spin and the $j$-th spin. $J_{ij}$ encodes the problem instance and can take arbitrary real values when real-world optimization problems are mapped onto the Ising model. Starting from an initial random spin configuration, the system iteratively updates $\sigma_i$ to reduce $H$ under the programmed $J_{ij}$. **Figure 1a** shows the concept of the proposed QD laser-based PIM and related optical routing system, where the QD laser and waveguide PD are integrated on a single chip. The nonlinearity of the optoelectronic feedback loop is employed to map the spin network onto the proposed system. The QD laser encodes the time-multiplexed spin value $\sigma_i[k]$ by exploiting its *LI* nonlinearity. The optical intensity is detected directly through the on-chip QD waveguide PD. Then the feedback term $f_i$ is calculated in the electrical domain and fed back to the laser to generate the next-iteration spin value $\sigma_i[k+1]$. Beyond functioning as the nonlinear core of the Ising machine, the QD laser can simultaneously serve as a light source for photonic applications, such as optical routing. In this architecture, the proposed Ising machine optimizes five routing paths, and the same QD laser provides optical output that directly feeds into programmable PICs, enabling routing optimization and optical transmission within a unified system. The mapping and optimization are detailed in the optical routing problem section. The scanning electron microscope (SEM) images of the QD laser-PD system are shown in **Fig. 1b.** The laser cavity and PD waveguide are separated by an etched isolation region with a spacing of approximately 5 µm. A rectangular mesa is formed by inductively coupled plasma (ICP) etching, which was stopped at the AlGaAs *n*-contact layer. A Ti/Pt/Au *p*-contact was deposited on the ridge mesa, while a Ni/Ge/Au/Ni/Au *n*-contact was formed on the exposed *n*-type layer. The lengths of the QD mode-locked laser and the PD are 850 µm and 220 µm, respectively. The detail fabrication process is described in Supplementary Information Section 1. **Figure 1b** illustrates the iterative computation process. At each iteration, the resulting signals are fed back to the QD lasers, which physically perform the nonlinear activation to generate the updated spin states. The spin vector is then multiplied by the coupling matrix, and noise is added in the electronic domain to obtain the feedback signals. Further computational details are provided in the Methods section and Supplementary Information Section 4. The programmable PIC, as depicted in **Fig. 1c**, consists of rectangular building blocks arranged in a grid. The chip was fabricated on a silicon-on-insulator (SOI) wafer using a CMOS-compatible process provided by CUMEC. The waveguide dimensions are 220 nm in height and 380 nm in width for O-band transmission, with a propagation loss of 2 dB/cm. Four Mach-Zehnder modulators (MZMs) are interconnected to construct one rectangular mesh unit. The full mesh has a footprint of 6.7 mm × 4.2 mm, with 100 electrical pads around its periphery. After packaging, the chip was optically coupled through two 10-channel fiber arrays with a 127 μm pitch. The heating electrodes were wire-bonded to a printed circuit board. The five-path planning result is presented in **Fig. 1c**, where high-speed optical signals are routed via the programmable PICs to the corresponding terminals.

## Characterization of QD Laser-PD System and Bifurcation

We characterize the performance of the QD laser and the waveguide PD. **Figure 2a** shows the flat-top comb spectrum of the QD mode-locked laser with a comb spacing of 50 GHz. The laser provides 20 channels within a 3-dB bandwidth, which supports multi-channel operation and makes it a suitable light source for programmable PICs. To evaluate the stability of the spin update, we measure the relative intensity noise (RIN) of the QD comb laser at different injection currents (**Fig. 2b**). The RIN at an RF frequency of 100 MHz remains at approximately -132 dBc/Hz, indicating low intensity noise during iterative updates.

Photodetector responsivity near 1310 nm is characterized under various bias voltages, as shown in **Fig. 2c**. Incident photons absorbed in the QDs generate electron-hole pairs that are collected via the applied reverse biased electric field. At higher reverse bias voltages, the responsivity increases since the stronger electric field enhances the photon absorption. The measured responsivity is ~0.12 A/W at -7 V. After accounting for ~30% reflection at the waveguide facet and an estimated 3 dB coupling loss, the internal responsivity is estimated to be ~0.34 A/W. **Figure 2d** shows the measured *LI* curves of the QD laser at 20 °C, obtained using the on-chip PDs. The threshold currents are ~25 mA and saturation occurs at ~325 mA. The *LI* curves exhibit high consistency across devices, enabling parallel computation. The *LI* characteristics can also be modified by applying different voltages to the saturable absorber. Further experimental details are provided in the Supplementary Information Section 2.

The nonlinear transfer function is derived from the measured *LI* curves by extracting the linear and saturation regions and applying an odd-symmetry extension to obtain the complete transfer function. **Figure 2e** compares the nonlinear transfer functions of the QD laser-based PIM and the OEO-based PIM. The QD laser’s intrinsic *LI* response offers a distinct physical mechanism to realize a nonlinear transfer function closely matching that of the OEO model. Notably, the effectiveness of this nonlinearity has already been validated on challenging NP-hard optimization instances[15,16,18]. At a spin update rate of 1 GHz, the measured nonlinear response exhibited fluctuations with a standard deviation of 1.5%, which has negligible impact on convergence or solution quality for Ising optimization. The nonlinear responses of the QD laser at different driving frequencies are presented in Supplementary Information Section 3. The robustness is confirmed across 20 runs at both 1 GHz and 1 kHz, all reaching the same maximum cut within a comparable number of iterations (see Methods section). Furthermore, owing to the tunability of the *LI* characteristics, the nonlinear transfer function can be tailored for different optimization tasks, which is a key advantage of the QD laser-based PIMs (Section 2 of the Supplementary Information for detailed *LI* curves).

Bifurcation, as a fundamental feature of the Ising machine, indicates that the system provides sufficient nonlinearity and feedback strength to sustain the required spin dynamics[23]. To test this condition, we operate the QD laser-PD system as an artificial spin network with 200 uncoupled spins. **Figure 2f** presents the spin-amplitude distribution after 50 iterations as the feedback strength $\alpha$ is increased across the bifurcation threshold. Below threshold, the system remains in a single stable state, with all spins distributed around zero. When $\alpha$ exceeds the threshold ($\alpha = 1$), the dynamics split into two stable fixed points. Consistent with a pitchfork bifurcation, the magnitude of the fixed-point amplitudes grows as $\alpha$ increases. **Figure 2g** shows the time evolution of all spins over 50 iterations at $\alpha = 2.0$, where each spin converges to one of the two stable states driven by noise. The histogram in **Fig. 2h** shows 101 spins in the spin-up state and 99 in the spin-down state, indicating nearly equal probability for the two configurations. Overall, these behaviors verify that the QD laser-PD system provides sufficient nonlinearity and feedback strength to maintain stable iterative spin evolution.

# QD Laser-PD Ising Solver

## 1. Benchmarking: max-cut of square lattice and Gset graphs

To demonstrate the capability of the QD laser-based PIM as a solver for optimization problems, we solve the max-cut problem on a 2D square lattice, which admits a polynomial-time solution, as well as on Gset graphs, which are NP-hard in the general case. The max-cut problem is mapped to an Ising model by encoding the graph structure into $J_{ij}$ with antiferromagnetic couplings ($J_{ij} = -1$) for all nonzero edges, such that the ground state yields the maximum cut. **Figure 3a** shows the mean cut value as a function of iteration over 20 runs on a 150×150 square lattice (22,500 spins), with error bars indicating run-to-run variability. After defining $J_{ij}$ for each lattice edge, the random initial spin configuration evolves toward a checkerboard pattern, and the max-cut value is reached in approximately 400 iterations. The success rate of reaching the maximum cut value indicates whether the PIM is trapped in local minima. The success rate versus iteration for the 150×150 square lattice is also shown in **Fig. 3a**. After about 400 iterations, 100% of instances can achieve the max-cut value, owing to the use of gradient noise[24], which enhances escape from local energy minima.

The Gset benchmark contains large, sparse graph instances and is widely used to assess the robustness and scalability of Ising machines. For the G22 graph (2,000 vertices, 19,990 edges, 39,980 nonzero coupling entries), our approach attains 98.45% of the best-known cut value (13,152), as shown in **Fig. 3b**. The proposed QD laser-based PIM achieves an 80% success rate in reaching 98% of the best-known cut value after 1,000 iterations. For the larger G67 graph (10,000 vertices, 20,000 edges, and 40,000 nonzero coupling entries), our method reaches 99.85% of the best-known cut value (6,950) (**Fig. 3c**), and ~100% of runs yield at least 96% of the best-known cut value. These results indicate that, for NP-hard cases, the system maintains a strong capability to avoid trapping in local energy minima. Overall, the demonstrated solution quality and scalability position the proposed architecture competitively among existing PIM platforms. A comprehensive comparison is summarized in **Table 1** and discussed in the Discussion and Conclusion section.

## 2. Number partitioning and parallel computing

The number partitioning problem (NPP) has an exponentially growing solution space,

where the number of possible partitions scales as $2^N$. Combined with numerous competing local minima in the energy landscape, this makes exhaustive search infeasible for larger instances and makes NPP a standard benchmark for Ising solvers. The goal is to divide a set of integers into two subsets such that the difference between their sums is minimized. We consider an example problem with ten nodes mapped onto a fully connected Ising model (**Fig. 3d**), where the coupling strengths $J_{ij}$ are determined by the magnitudes of the integers. Each spin represents one element of the set, and its final state determines the subset to which the element belongs. The difference between the two subsets converges to zero after approximately 100 iterations. We further solve number partitioning instances by increasing problem sizes, scaling up to 300 elements. The fitted trend shows that the required iteration count grows exponentially with the problem size, indicating the intrinsic complexity of the task.

Efficient solutions rely on parallel spin updates, which are particularly important in large-scale NP-hard optimization problems. We assign each site of a 2×2 square lattice to a separate laser-PD system and introduce antiferromagnetic coupling between nearest neighbors. At each iteration, the feedback for all four spins is calculated from the preceding spin state. The four lasers then apply their nonlinear responses in parallel, and the corresponding PDs read out the updated spin amplitudes. **Figure 3e** shows the time evolution of each spin amplitude together with the initial and optimized patterns. Although spins 1 and 3 start with similar amplitudes near zero, they evolve towards opposite orientations. By approximately the 20th iteration, spins 1 and 4 approach −1, while spins 2 and 3 approach +1. The resulting checkerboard pattern satisfies all four nearest-neighbor couplings and persists throughout the remaining iterations despite small fluctuations in amplitude. In this work, four-spin updates are experimentally demonstrated using four laser-PD systems, limited by the available source measurement units (SMUs). Measurements on additional devices show good device-to-device uniformity in the *LI* curves and demonstrate that these curves can be tuned by varying the saturable absorber bias voltage (Section 2 of the Supplementary Information). With additional driving electronics, the system can be readily expanded to a larger number of spins for high-throughput optimization. The extremely compact device footprint ensures straightforward scalability to tens or even hundreds of spins for synchronous parallel updates, thereby significantly improving computational efficiency.

## 3. Optical routing problem

The objective of computational optical routing is to configure large-scale programmable PICs to enable multifunctional analog signal processing. In our system, the QD lasers have two optical outputs, one serving the PIM and the other driving the optical router. This shared source enables joint computation and signal delivery, making optical routing a practical optimization task for PIM operation.

**Figure 4a** presents the overall architecture of the proposed PIM and the optical router. During Ising computation, an arbitrary waveform generator (AWG) drives the laser, and a real-time oscilloscope records the PD photocurrent. After the Ising computation is complete, an SMU supplies a constant current to the same laser, which then serves as the light source for the programmable PICs. A pattern generator drives the optical modulator with a 0.9 V peak-to-peak RF signal, and a sampling oscilloscope records the resulting high-speed optical signals. The optical path configuration is controlled by a multi-channel voltage source applied to the programmable PICs, where 50 MZMs are interconnected to construct a 10-input, 10-output photonic mesh. Each MZM acts as a routing node with two inputs ($q_1$, $q_2$) and 2 outputs ($q_3$, $q_4$). The node state is controlled by a heater-based phase shifter via the thermo-optic effect. The phase $\theta$ is modulated between 0 and $\pi$ to realize the “cross” and “bar” switching states. The state of each node is represented by $q_{n,i}$, where $q_{n,i} \in \{0, 1\}$ indicates whether the $i$-th port of node $n$ is occupied. $q_{n,i} = 0$ indicates that the path bypasses the corresponding segment, whereas $q_{n,i} = 1$ indicates that the path traverses it, enabling deterministic routing control at the node level. Each binary variable $q \in \{0, 1\}$ is mapped onto an Ising spin variable through $\delta = 2q-1$, where $\delta \in \{1, -1\}$. After the optimization determines the spin configuration, the port occupation is recovered via the inverse mapping $q = (\delta+1)/2$. The resulting port states are then translated into phase settings at the MZM heaters to program the mesh. **Figure 4b** shows the mapping and optimization process.

After completing the node modeling, the constraint matrices are established to formulate and solve the path-planning problem. Five routing paths are optimized under the following constraints: (i) each path occupies an equal number of ports; (ii) the input and output ports of each path are fixed; (iii) ports are not shared between different paths; and (iv) the total number of occupied ports is minimized to reduce loss. We incorporate five constraint matrices to enforce these objectives, with detailed formulations provided in the Supplementary Information Section 5. **Figure 4c** depicts the evolution of Ising energy, which gradually reaches its minimum as the number of iterations increases. The inset of **Fig. 4c** shows the corresponding five-path solution at the minimum Ising energy. All five paths connect their designated input and output ports with equal lengths and pass through shared crossing nodes without interfering with each other. As a result, all routing requirements are satisfied. The optical transmission through the mesh is evaluated before and after optimization. **Figure 4d** illustrates the pre-optimization transmission, where optical signals are launched from input ports 0-9, and the output powers at all ports are recorded. After Ising optimization, the five routing paths demonstrate uniform transmission. **Figure 4e** shows the transmission spectra of five channels centered at 1310 nm with 50 GHz spacing. The insertion-loss variation among the five routes is below 0.58 dB, owing to the path-length equalization constraint in the Ising optimization. The residual variation is mainly attributed to fabrication errors. **Figure 4f** displays the 32 Gbit $s^{-1}$ non-return-to-zero (NRZ) signals transmitted through the five routes, with a maximum signal-to-noise ratio (SNR) degradation below 0.64 dB. In addition, we operate the programmable PICs using the QD mode-locked laser as the light source and the insertion losses of the five paths remain highly consistent (see Supplementary Information Section 6). Together, these results demonstrate the reconfiguration of the programmable PICs enabled by the QD laser-based PIM and support high-speed, multi-wavelength optical routing.

## Discussion and Conclusion

Photonic Ising machines have attracted growing interest for solving complex optimization problems. Existing architectures differ widely in physical implementation, scalability, and integration strategy. A quantitative comparison of representative systems is summarized in **Table 1**. OEO-, OPO-, and SLM-based PIMs exhibit strong solving performance, but the reliance on multiple functional modules and bulk components can increase footprint and hinder high-density integration. In contrast, the proposed QD laser-based PIM monolithically integrates the QD laser and PD on a single chip, eliminating long fiber cavities and external optical components. The integration enables higher density while maintaining competitive solution quality across multiple benchmarks and application-oriented tasks, including NPP,

G22, G67, large-scale square lattice problems, and a real-word problem (optical routing). At a spin update rate of 1 GHz, the estimated time-to-solution (TTS) is on the millisecond timescale and could be further reduced by using a pipelined ASIC for coupling calculations. A central distinction from other PIM architectures is that the laser is not treated as an auxiliary source. Instead, the architecture uses laser’s *LI* nonlinearity as the computing primitive, with direct intensity readout through an on-chip photodetector. This design choice allows the same device to function as both the nonlinear computing element and the optical source for downstream photonic systems, which improves compatibility with practical PIC platforms and reduces deployment complexity. In the optical-routing demonstration, the III–V QD laser and the separately fabricated silicon PIC operate together as a two-chip optical communication system. After the Ising solver determines the five routes, the silicon mesh is configured accordingly, and the same QD laser supplies the optical carrier for data transmission. This demonstration establishes a path toward high-speed photonic networks in which the light source itself computes the routes that carry its data.

Several opportunities remain to further improve speed and integration. First, the QD laser and photodetector exhibit measured 3-dB bandwidths of 5.7 GHz and 1.8 GHz (see Section 2 of the Supplementary Information for details), respectively, and stable spin updates have been experimentally demonstrated at 1 GHz. Further optimization of the cavity and high-frequency electrode design can push these device bandwidths even higher, enabling faster spin-update rates. This is consistent with directly modulated semiconductor lasers used in high-speed optical communication systems[25,26]. Second, the present architecture performs linear matrix multiplication in the electrical domain. Monolithic integration of electro-absorption modulators with the laser and photodetector could shift this linear computation stage to the optical domain[27-29], reducing electrical overhead and improving overall efficiency. Together, these advances would move the current optoelectronic architecture into a fully integrated photonic computing engine with higher speed and reduced system complexity.

In conclusion, we demonstrate an optoelectronic PIM in which the nonlinear Ising update is implemented by the *LI* response of a monolithically integrated QD laser, and the state is read out by an on-chip PD. The same laser simultaneously supports multi-wavelength operation for programmable PICs routing, linking optimization and photonic-system operation within a unified hardware stack. The integrated nonlinear core occupies ~0.25 $mm^2$, while achieving competitive max-cut results on graph benchmarks and enabling a task-level routing demonstration. Future work will focus on (i) replacing laboratory instrumentation with integrated high-speed drive and readout electronics to remove the current update-rate bottleneck, (ii) moving coupling computation toward integrated optical weighting and modulation to reduce I/O overhead, and (iii) systematically quantifying energy-to-solution, device-to-device variability, and robustness across broader problem classes using wafer-scale characterization and standardized benchmarks. These steps provide a direct path toward compact optimization engines for real-time control of large programmable photonic circuits and related NP-hard routing and assignment problems.

## Methods

### Principle of on-chip QD laser-based Ising machine

It is essential to demonstrate the equivalence of the nonlinear transfer functions in the Ising model. A simple nonlinear transfer function (**Fig. 2e**) and the time evolution of the $i$-th spin $x_i[k]$ during iteration step $k$ can be described as:

$$x_i[k+1]=f_{nl}\left(\sum_{j=1}^{N} W_{i,j}x_j[k]+\eta_i[k]\right) \tag{2}$$

$$f_{nl}(x)=\text{sgn}(x)f_{laser}(x) \tag{3}$$

where $f_{laser}$ is the function of the *LI* curve, $\eta$ represents the gradient-descent-inspired noise, $W$ is the flattened coupling matrix $W=\alpha I-\beta J$, $\alpha$ and $\beta$ represent the feedback and coupling coefficients at each iteration, respectively. $f_{nl}$ is the nonlinear function obtained by measured *LI* curve. The remaining half of the function is obtained from imposing odd symmetry. Slight variations in the *LI* characteristics among devices lead to correspondingly minor differences in the nonlinear response functions. The detailed algorithmic framework is provided in Supplementary Information Section 4.

### Max-cut

To formulate the max-cut problem mathematically, we assign a binary spin variable $\sigma_i \in \{+1, -1\}$ to each vertex $i$, indicating its membership in one of the two subsets. An edge contributes to the cut only when its two endpoints belong to different subsets. Under this representation, the cut value $C$ can be expressed as:

$$C=\sum_{i,j} k_{ij}\frac{1-\sigma_i\sigma_j}{2} \tag{4}$$

where $\sigma_i$ is the spin value of the vertex $i$, which takes values $\pm 1$ indicating the spin up and spin down. $k_{ij}$ denotes the weight of the edge connecting vertices $i$ and $j$ in the given graph. The term $(1-\sigma_i\sigma_j)/2$ evaluates to 1 when vertices $i$ and $j$ have opposite spins (indicating a cut edge), and to 0 when their spins are identical. Then the corresponding max-cut Hamiltonian $H = E-C$. For a fixed graph $E$, the total edge weight is constant. The Hamiltonian can be written as a constant minus the cut value. Therefore, minimizing $H$ is equivalent to maximizing $C$.

## Number partitioning

The computational goal of the number partitioning is to split the set $S$ into two subsets $S_1$ and $S_2$ with the minimum difference between their sums. In our experiment, we select a set of $N$ positive integers and assign a spin value to each number $\sigma_i \in \{+1,-1\}$ to each number. The difference between the two subset sums can be written as:

$$\Delta=\sum_{S_i\in S_1} S_i-\sum_{S_i\in S_2} S_i=\sum_{i=1}^{N} S_i\sigma_i \tag{5}$$

Consequently, the partitioning objective can be reformulated as minimizing the squared difference, which gives rise to the number-partitioning Hamiltonian:

$$H=\Delta^2-\sum_{S_i\in S} {S_i}^2=\sum_{i,j|i\neq j}^{N} S_iS_j\sigma_i\sigma_j \tag{6}$$

Minimizing the Hamiltonian directly reduces the difference between the two subset sums. The number-partitioning problem corresponds to a fully connected Ising model, where the coupling coefficients are given by:

$$J_{ij}=S_iS_j \tag{7}$$

## Optical routing

Each node port is encoded as a binary variable $q_i$, which is mapped to an Ising spin via the transformation:

$$\sigma_i=2q_i-1 \tag{8}$$

The routing constraints are imposed through five penalty functions, forming a quadratic objective function in QUBO form. The corresponding QUBO matrix defines the coupling matrix of the Ising model. The resulting Ising Hamiltonian can be written as:

$$H=-\frac{1}{2}\sum_{i<j} J_{ij}\,\sigma_i\sigma_j \tag{9}$$

Here, $J_{ij}$ represents the spin-spin coupling coefficients derived from the QUBO matrix, and $h_i$ denotes the effective bias terms. The detailed derivation of the penalty functions and the mapping procedure are provided in the Supplementary Information Section 5.

## Experimental setup

The fabricated on-chip QD laser-PD systems were mounted on a thermoelectric cooling stage to maintain stable operation at a temperature of 20 °C. An AWG (Tektronix AWG70002A) was used to drive the laser, and the corresponding signals from the PD were measured using a real-time oscilloscope (Tektronix DPO72004C). The measured signal was digitized and processed by the computer to calculate the next spin state, after which the updated control command was sent back to the AWG to close the feedback loop. The spin update frequency was 1 GHz. For the optical routing measurement, a commercial lithium niobate modulator (Exail, MX1300-LN-40) was used to modulate the optical signal. The RF signal was applied to the modulator using a pattern generator (Keysight, M8045A), and the eye diagram was recorded with a sampling oscilloscope (Keysight, N1092C). The optical signals emerging from the programmable PIC were amplified using an optical amplifier (FiberLabs, AMP-FL8611-OB). A multi-channel programmable voltage source (Time-Transfer, T2-MS64-90CCR20V) was used to control the state of each MZM unit in the programmable PIC.

## Noise scheduling and the effect of spin-update noise

To promote exploration during the early iterations and allow the spins to settle as the optimization progresses, we add a zero-mean Gaussian perturbation to each spin in the electronic feedback loop. The standard deviation of this perturbation decreases with iteration number. **Extended Data Fig. 1a** shows the mean and standard deviation of the injected noise across the 22,500 spins, and **Extended Data Fig. 1b** shows the perturbations applied to individual spins at iterations 1, 20, 100, 400 and 800, respectively. To assess the effect of the noise schedule, we compare it with Gaussian noise of fixed standard deviation (0.005) on a 150 $\times 150$ square lattice at spin-update rates of 1 kHz and 1 GHz (**Extended Data Fig. 1c and d**, respectively). At 1 kHz, the laser is driven by a source measure unit, enabling stable spin updates, whereas AWG-driven operation at 1 GHz introduces fluctuations with a standard deviation of approximately 1.5%. At both rates, the decreasing noise schedule reaches the maximum cut value of 44,700. By contrast, under fixed-amplitude noise, the mean cut value plateaus below this optimum over the 800 iterations because the system becomes trapped in local optima. This behavior is consistent with larger initial perturbations helping the system escape local optima and smaller subsequent perturbations allowing it to settle into the checkerboard ground state.

To further evaluate the effect of noise introduced by high-speed spin updates, we then hold the injected noise schedule fixed and compare the cut trajectories at 1 kHz and 1 GHz (**Extended Data Fig. 1e**). Despite these fluctuations at high speed, the cut trajectories follow a similar evolution at the two update rates and both reach the maximum cut value of 44,700 by approximately iteration 400. Thus, for this lattice and noise schedule, the additional fluctuations at 1 GHz have little effect on convergence or final solution quality.

## Acknowledgements

This publication is based upon work supported by the King Abdullah University of Science and Technology (KAUST) under Award No. RFS-TRG2024-6196, ORFS-CRG12-2024-6487, BAS/1/1700, RFS-OFP2023-5558, and 5939. The authors thank Prof. Guanyu Chen for valuable discussions.

## Author Contributions

H.Y., Z.Z., and Y.W. conceived the idea of the Ising architecture. H.Y. and Z.Z. developed the theoretical framework. X.W. designed the programmable PICs for the optical routing. Y.S. and X.O. fabricated the QD laser and photodetector. H.Y., X.W., A.M. and Z.L. designed the experiments, built the experimental setup, and conducted the experimental measurements. H.Y. wrote the manuscript with input from others. Y.W. supervised the project. All the authors discussed the data and contributed to the manuscript.

## Disclosures

The authors declare that they have no competing interests.

## Data Availability

All relevant data are included in the manuscript; further data are available upon reasonable request.

## Code Availability

The code that supports the findings of this study are available from the corresponding author upon request.

**Table 1 Comparison of recent photonic Ising machines**

| Type | Functional architecture | Task | Number of spins | Solution quality | Number of iterations | TTS | Year |
|---|---|---|---|---|---|---|---|
| On-chip laser-PD | Shared laser for nonlinear computation and optical-network operation | Optical routing | 1,100 | 100% | 732 | 286.3 ms$^{\dagger}$<br>222.41 ms$^{*}$ | 2026 (This work) |
| | | NPP | 300 | 100% | 7,980 | 3.115 s$^{\dagger}$<br>185.47 ms$^{*}$ | |
| | | G22 graph | 2,000 | 98.45% | 800 | 313.61 ms$^{\dagger}$<br>10.01 ms$^{*}$ | |
| | | G67 graph | 10,000 | 99.85% | 800 | 320.01 ms$^{\dagger}$<br>16.41 ms$^{*}$ | |
| | | Square lattice | 22,500 | 100% | 400 | 165.01 ms$^{\dagger}$<br>18.15 ms$^{*}$ | |
| OEO | Separate laser source and nonlinear modulator | Traffic | 485 | 99.83% | 279 | 2.71 ms | 2026[4] |
| | | I4096 | 4,096 | N/A | 23 | 1.71 ms | |
| | | Protein folding | 630 | 99.7% | 200 | 2.34 s$^{\dagger}$<br>100 μs$^{*}$ | 2025[16] |
| | | NPP | 256 | 100% | 572 | 14.08 s$^{\dagger}$<br>353.64 μs$^{*}$ | |
| | | G22 graph | 2,000 | 99.48% | 800 | 12.3 s$^{\dagger}$<br>400 μs$^{*}$ | |
| | | G81 graph | 20,000 | 96.36% | 800 | 29.3 s$^{\dagger}$<br>754.72 μs$^{*}$ | |
| | | Square lattice | 41,209 | 97.3% | 1000 | 75.16 s$^{\dagger}$<br>1.936 ms$^{*}$ | |
| | | G22 graph | 2,000 | 97% | 2,000 | 3.56 ms$^{\dagger}$ | 2024[19] |
| | | Square lattice | 16,384 | N/A | 2,000 | 800.74 s$^{\dagger}$ | |
| | | Square lattice | 25,600 | 100% | N/A | 22.4 μs | 2022[17] |
| | | Mobius ring | 56 | 100% | 20 | 4.5 μs | |
| OPO | Optical parametric oscillator network with a kilometer-scale fiber cavity | 1D ring | 16 | 100% | 10,000 | N/A | 2016[30] |
| | | Mobius ring | 100 | 100% | 300 | 480 μs | 2016[10] |
| | | random cubic | 100 | 100% | 125,000 | <200 ms | |
| | | K2000 | 2,000 | N/A | 1,000 | 5 ms | 2016[9] |
| | | G22 graph | 2,000 | 99.17% | 1,000 | 5 ms | |
| | | G39 graph | 2,000 | 96.68% | 1,000 | 5 ms | |
| | | random graph | 100,000 | N/A | 890 | 21.9 ms | 2021[8] |
| SLM | Spatial light modulation and optical detection | 1D ring | 7 | 100% | N/A | 150 ms | 2019[12] |
| | | Mobius ring | 75,076 | N/A | 1,000 | N/A | |
| | | Mobius ring | 16 | 100% | 600 | 6 s[†] | 2019[31] |
| | | Ferromagnetic Ising model | 40,000 | 87% | 1,000 | 325 s | 2019[13] |
| | | random graph | 30 | 85% | 2,000 | 640 s[†] | 2024[32] |

Note: TTS, time-to-solution; OEO, optoelectronic oscillator; OPO, optical parametric oscillator; SLM, spatial light modulator; NPP, number partitioning problem. [†]Estimated. [*]Estimated using a dedicated ASIC.

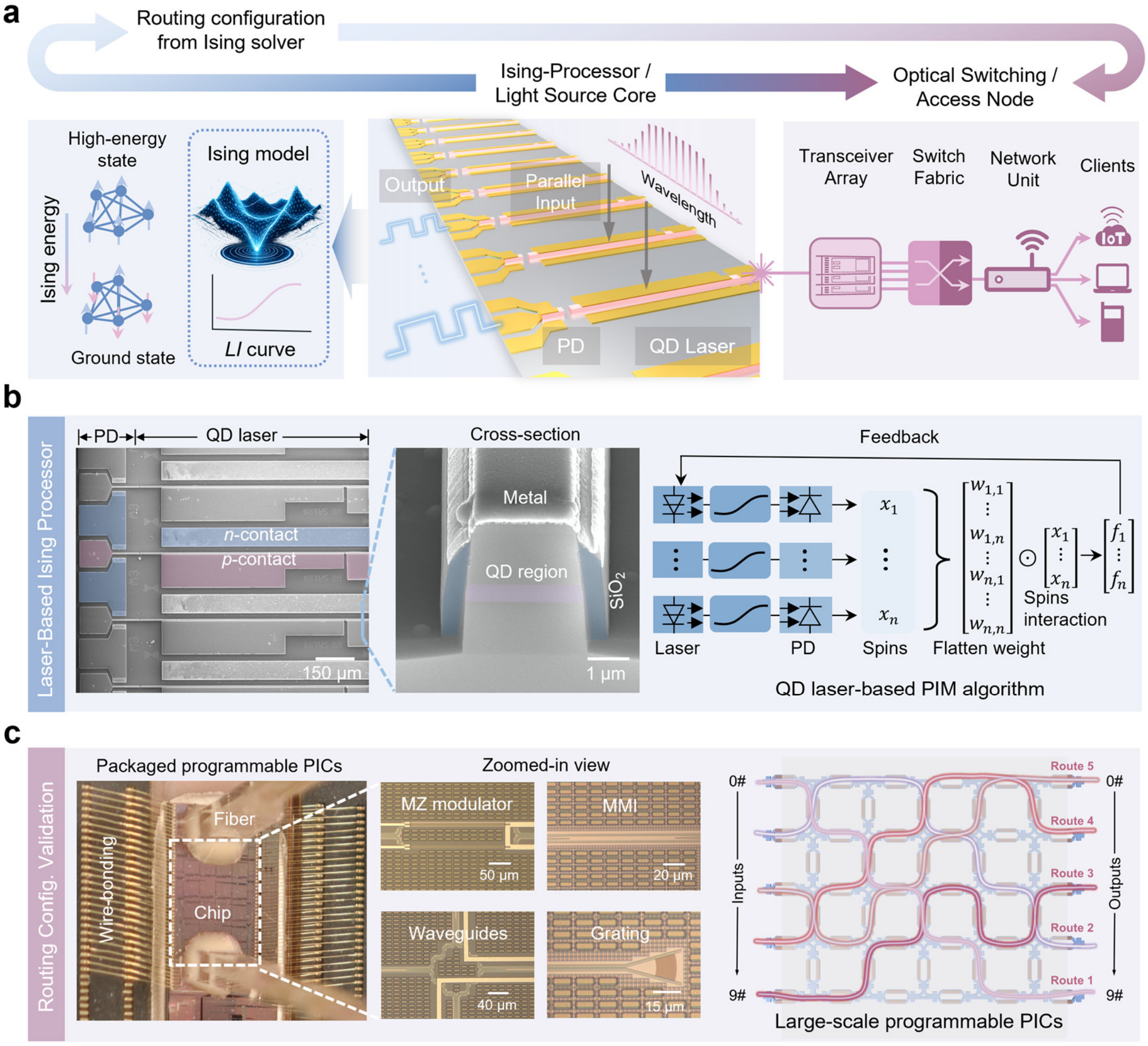

**Fig. 1. Schematic of the basic configuration of the QD laser-PD system for the photonic Ising machine and the associated PICs. a,** Conceptual illustration of the QD laser-based PIM and the mapping of combinatorial optimization problems, such as optical path planning, onto the Ising model. **b,** SEM images of the fabricated QD laser, PD, cross-section of the mesa, and the operating algorithm of the PIM. **c,** Photographs of the packaged programmable PICs, zoomed-in view of the devices, and the optimized routing configuration obtained using the QD laser-based PIM.

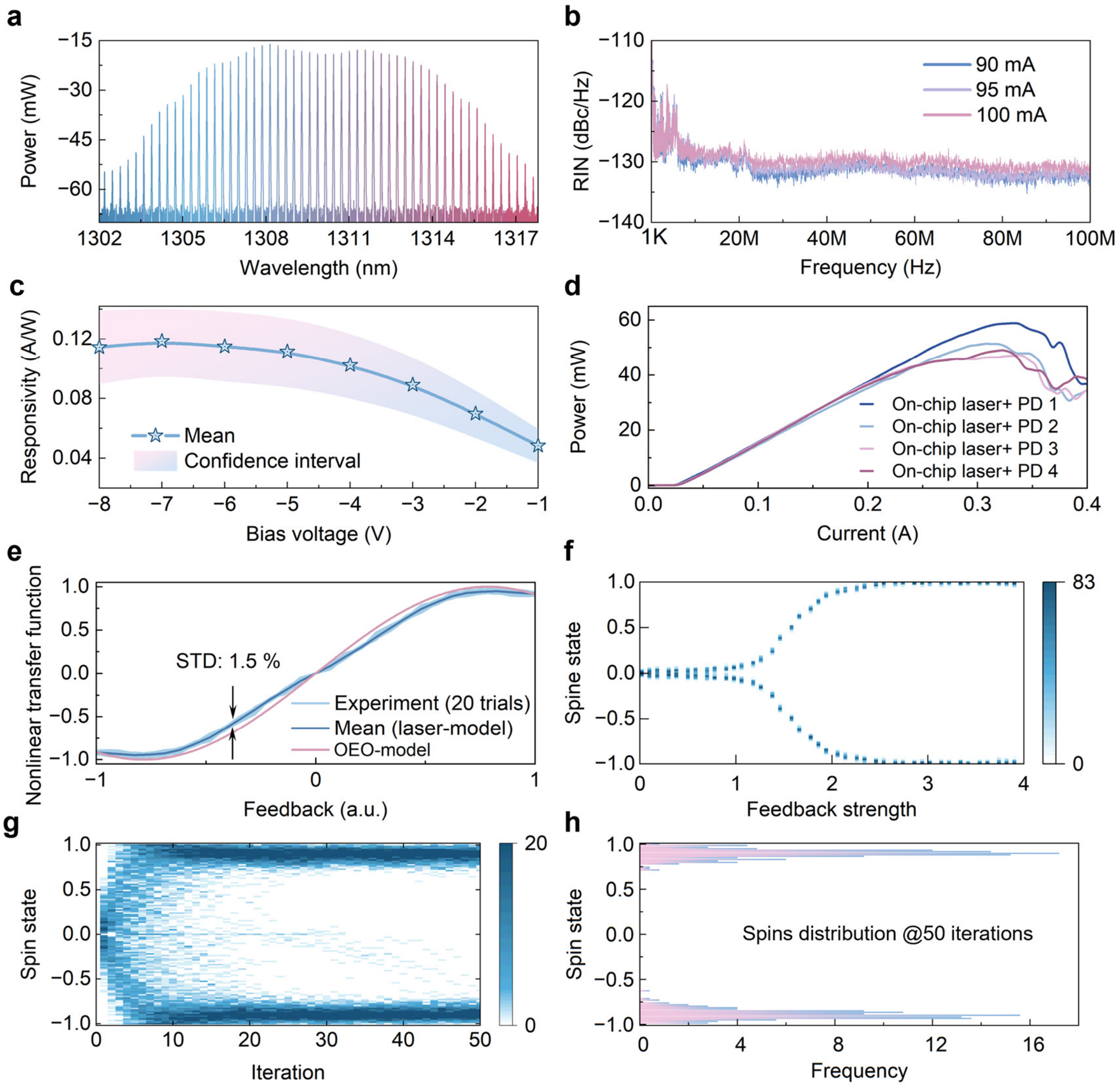

**Fig. 2. Characterization of QD laser-PD system and Bifurcation. a,** Spectrum of the mode-locked laser. **b,** RIN of the QD laser at different injection currents. **c,** Responsivity of the PD at different bias voltages. **d,** *LI* curves of the QD lasers, the power is detected by on-chip PD. **e.** Nonlinear transfer functions for the QD laser-based model at 1GHz, and the OEO model. STD, standard deviation. **f,** Distribution of the bifurcation dynamics versus the feedback strength. The color indicates the number of uncoupled artificial Ising spins in a given state after 50 iterations. **g,** Heatmap of the time evolution of spin amplitude at a feedback strength of $\alpha= 2.0$. **h,** Histogram of the spin states at the final iteration (50 iterations).

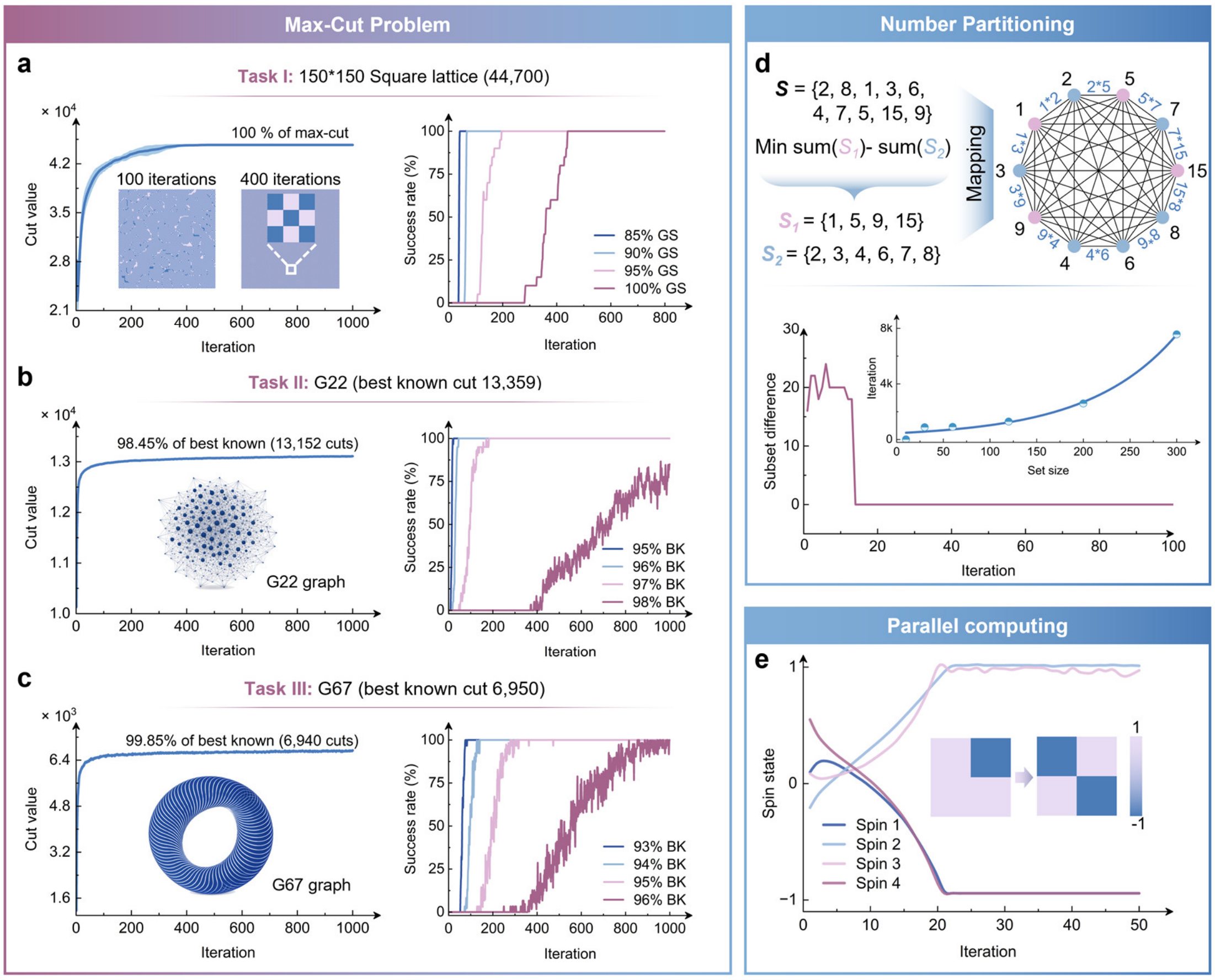

**Fig. 3. Benchmarking results, number partitioning problem and parallel computing.** **a,** Time evolution of the cut value on a 150×150 square lattice (22,500 spins) over 20 experimental runs. The insets show snapshots of the spin domain evolution across iterations. Success rates for 150×150 square lattice in 20 independent trials to reach 100%, 95%, 90%, and 85% of the ground state. **b,** Time evolution of the cut value on the G22 graph over 20 experimental runs. The system achieves 98.45% of the best-known (BK) cut, reaching a cut value of 13,152. The inset shows the corresponding coupling matrix with 1% edge density and binary weights of 0 and 1. Success rate for G22 graph in 20 independent trials to reach 98%, 97%, 96%, and 95% of the BK cut value. **c,** Time evolution of the cut value on the G67 graph over 20 experimental runs. The system reaches a solution quality exceeding 99.85%, with a cut value of 6,940. The inset shows the G67 planar graph with weight values of +1 and -1. Success rates for G67 graph in 20 independent trials to reach 96%, 95%, 94%, and 93% of the BK cut value. **d,** Diagram of the number partitioning problem, and 10 numbers partitioning problem, and modelled as an all-to-all connected graph. Subset difference evolution of the 10 numbers partitioning problem. The inset shows the number of iterations required to reach the ground state for different problem sizes of the number partitioning problem. **e,** The four spins Ising problem with parallel computing. Time evolution of four spin amplitudes. The four QD laser-PD systems represent the four spins, and synchronize update the spin states.

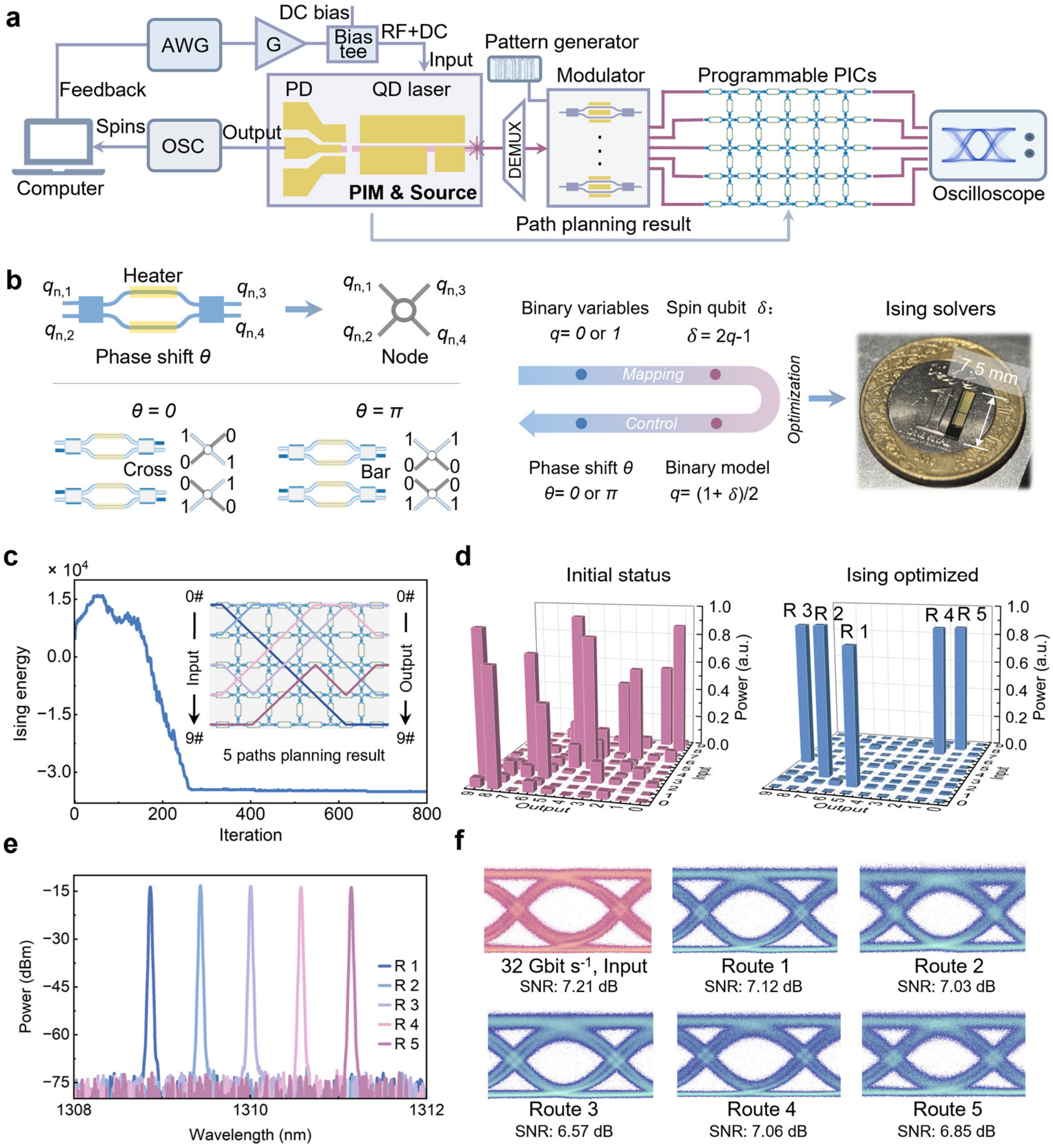

**Fig. 4. Optical path routing problem.** **a,** Schematic of the QD laser-based PIM and optical routing setup. DEMUX, demultiplexer. **b,** Mapping between MZM switching states and binary decision variables. The “cross” state corresponds to a phase shift of $\theta = 0$, while the “bar” state corresponds to $\theta = \pi$. Schematic of Ising-driven path control in the programmable PICs. Image of the fabricated QD laser-PD chip. **c,** Ising energy evolution of the routing path planning. The inset shows the optimized 5×5 optical routing configuration. **d,** Test results of the initial path optical signal processing, and selective five path optical signal processing after reconfiguration. **e,** Output spectra with wavelengths at 1308.86 nm for route 1 (R 1), 1309.43 nm for route 2 (R 2), 1310 nm for route 3 (R 3), 1310.57 nm for route 4 (R 4), and 1311.14 nm for route 5 (R 5). **f,** Input eye diagram (pink) at a rate of 32 Gbit $s^{-1}$, and the 32 Gbit $s^{-1}$ eye diagrams (blue) after passing through each route.

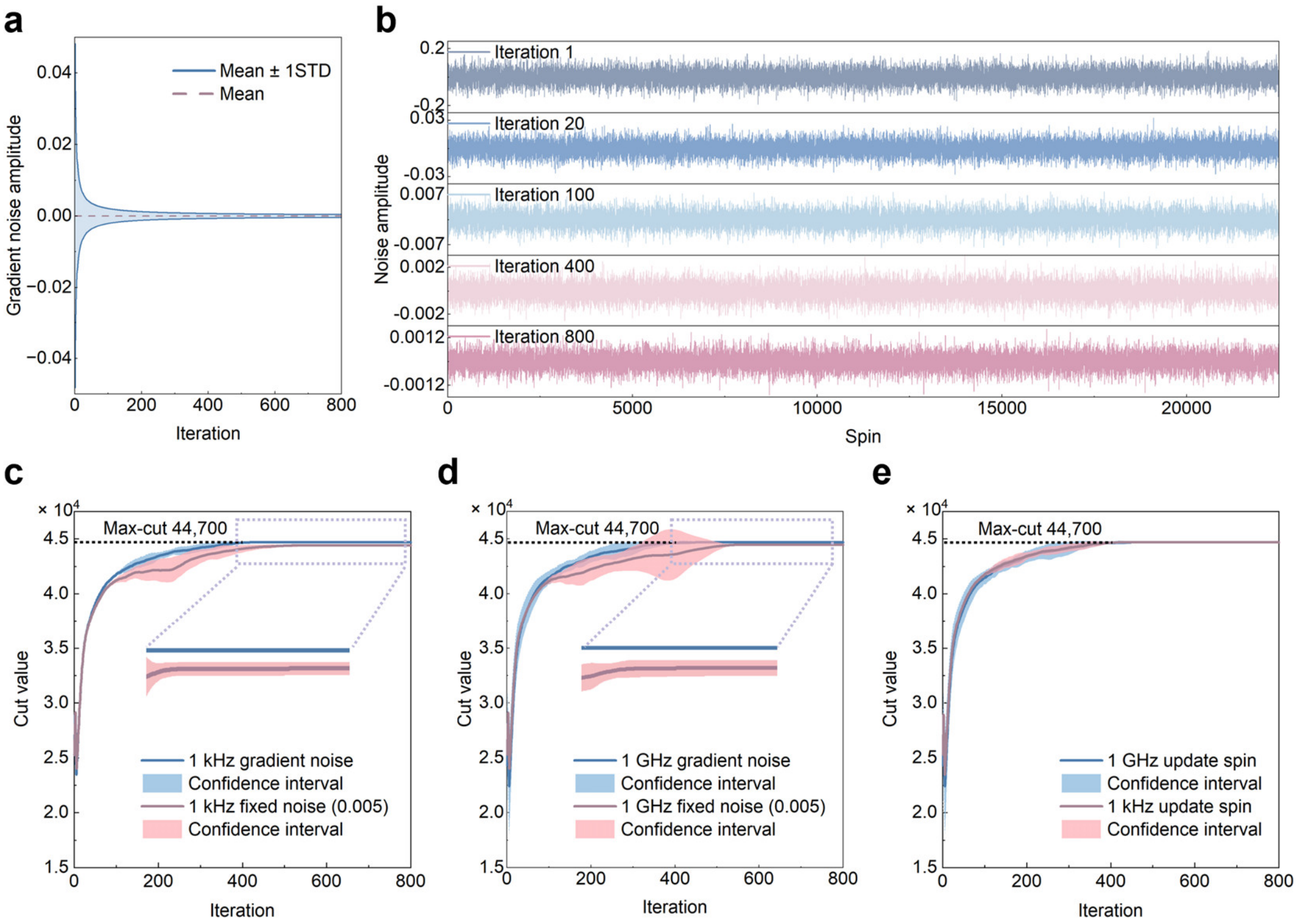

**Extended Data Fig. 1. Effects of noise scheduling and spin-update rate on max-cut convergence.** **a**, Injected noise amplitude over iterations. **b**, Noise across spins at selected iterations. **c**, Noise schedule comparison at 1 kHz. **d**, Noise schedule comparison at 1 GHz. **e**, Max-cut convergence at 1 kHz and 1 GHz, respectively.

**Supplementary information**

# Programmable Quantum Dot Laser Ising Machine with Compute–Source Integration

**Hongyan Yu[1,#], Zhican Zhou[1,#], Xuhao Wu[1,#], Ying Shi[1], Xiangpeng Ou[1], Zichun Lin[1], Aleksandr Movsisian[1], and Yating Wan[1,*]**

[1]Integrated Photonics Lab, Computer Electrical and Mathematical Sciences and Engineering, King Abdullah University of Science and Technology (KAUST), Thuwal, 23955, Saudi Arabia

[#]These authors contributed equally to this work

[*]Corresponding author, yating.wan@kaust.edu.sa

# 1. Fabrication of the Device

The fabrication of the quantum dot (QD) mode-locked lasers (MLLs) and integrated photodetectors (PDs) followed a multi-step process, as illustrated in **Fig. S1**. The process starts with an InAs/GaAs QD epitaxial wafer grown on a GaAs substrate. A 300-nm-thick $SiO_2$ layer was deposited by plasma-enhanced chemical vapor deposition (PECVD) to serve as the initial dielectric layer. A hard mask was then defined to pattern the mesa regions. A deep mesa etch was subsequently carried out using inductively coupled plasma (ICP) etching (Oxford Cobra 300 system) to a depth of approximately 3.8 μm, reaching the *n*-type GaAs contact layer to ensure efficient current injection. The *n*-type ohmic contact metal stack (Ni/Ge/Au/Ni/Au) was deposited by electron-beam evaporation and thermally annealed to achieve low contact resistance. After metallization, an additional $SiO_2$ layer was deposited for surface passivation and sidewall protection, thereby suppressing surface recombination. Electrical isolation between the gain section and the saturable absorber section of the MLLs was implemented by defining a hard mask followed by a 600-nm dry etch. Contact vias were then opened through lithography and etched to expose both the *p*- and *n*-contact regions. The *p*-type contact metal stack (Ti/Pt/Au) was subsequently deposited on the mesa top by sputtering using a lift-off process. Finally, thick probe pads (Ti/Au) were formed to facilitate electrical probing and wire bonding. One laser facet was formed by cleaving without any facet coating. The opposite side retained the etched III-V facet as the mirror and was integrated with the PD a separation of approximately 5 μm.

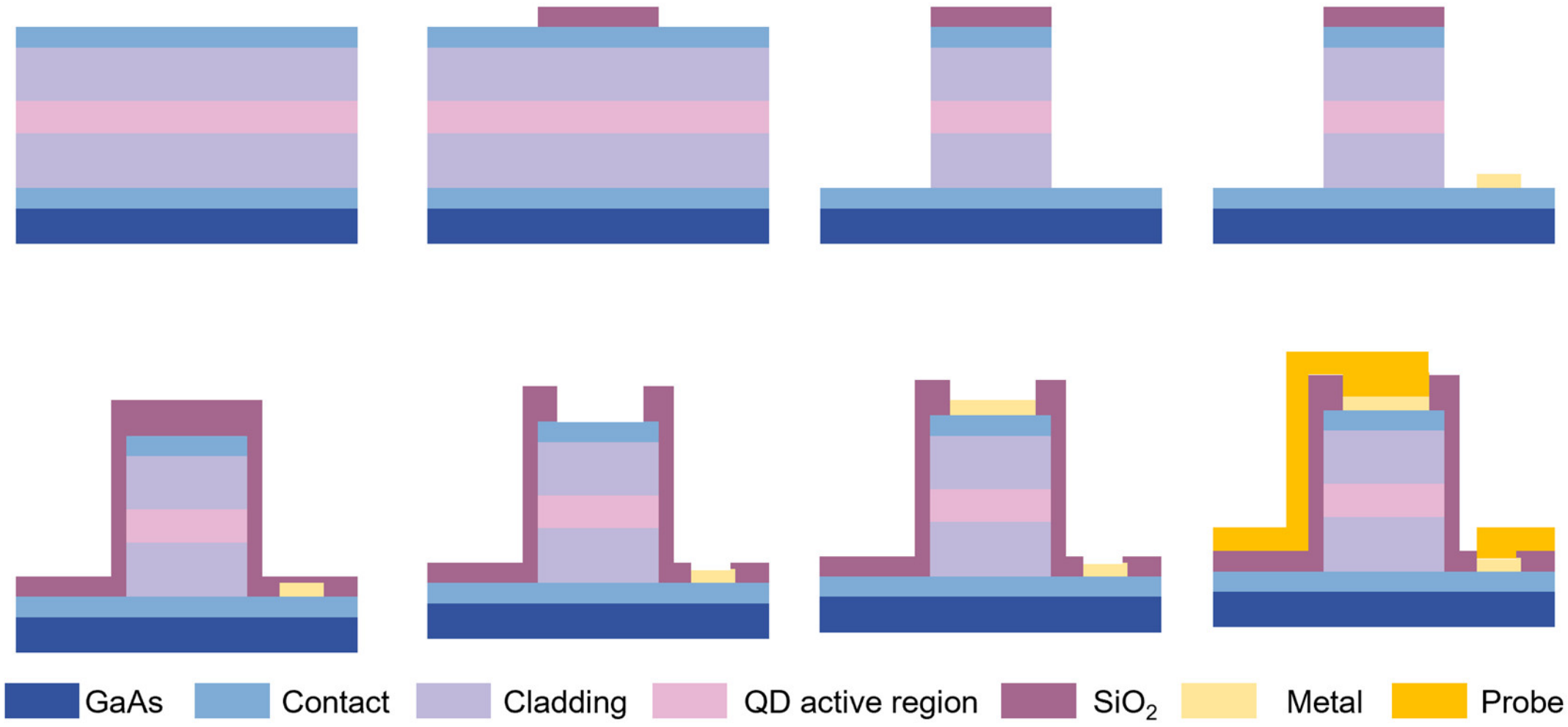

**Fig. S1.** Fabrication process flow for the QD lasers and photodetectors.

**Figure S2** shows the SEM images of the fabricated QD laser and PD. The gap between the QD laser and PD is designed 5 μm. The light from the laser can be directly detected by the on-chip PD.

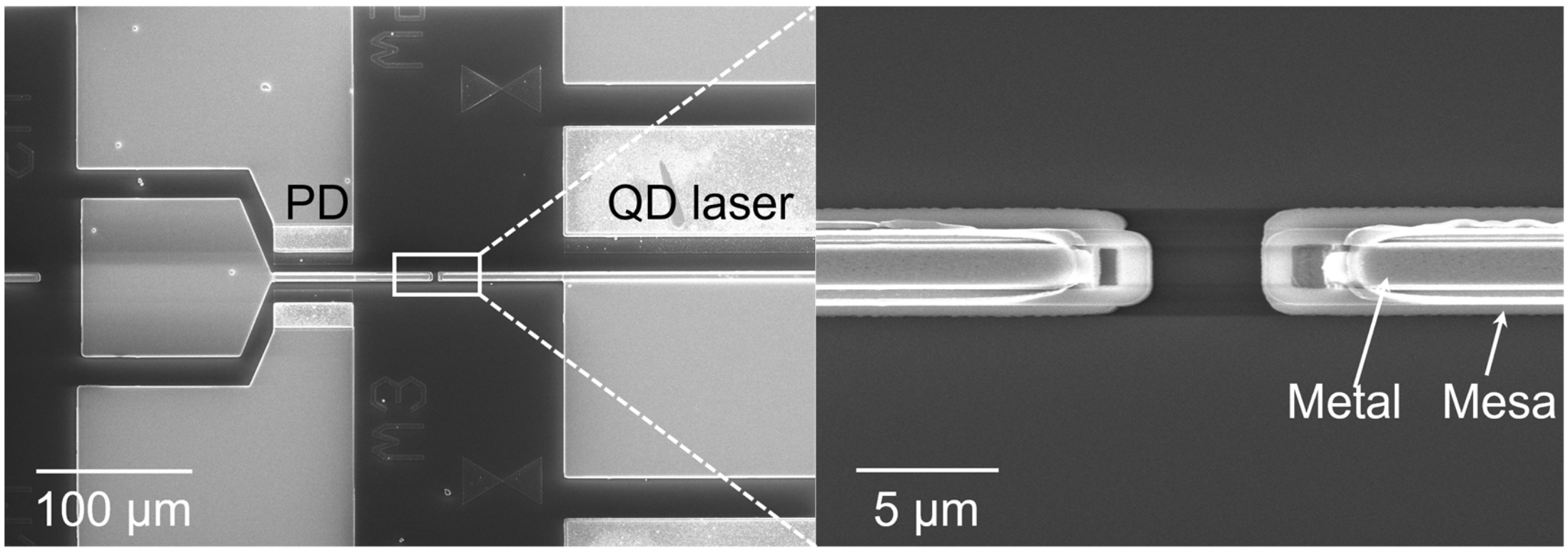

**Fig. S2.** SEM images of the QD laser and photodetector.

The detailed stack information of III-V material wafer is summarized in **Table S1**. The active region consists of eight stacked layers of InAs QDs embedded in an InGaAs dot-in-a-well (DWELL) configuration to enhance carrier confinement and optical gain.

**Table S1.** Epitaxial structure of an QD laser and photodetector on a GaAs substrate.

| # Materials | Thickness (nm) | Doping ($cm^{-3}$) | Function |
| --- | --- | --- | --- |
| 1 p-GaAs | 100 | 2 E19 | P-contact |
| 2 p-GaAs | 300 | 1.4 E19 | P-contact |
| 3 p-AlGaAs | 20 | 1.4 E19 | Grading |
| 4 p-AlGaAs | 1000 | 7 E17 | P-cladding |
| 5 p-AlGaAs | 400 | 4.2 E17 | P-cladding |
| 6 p-AlGaAs | 20 | 4.2 E17 | Grading |
| 7 GaAs | 20 | UID | Waveguide |
| 8 GaAs (Barrier) | 40 (×8) | Partial p-doped | Barrier |
| 9 InAs QDs | | UID | Active QDs |
| 10 GaAs | 60 | UID | Waveguide |
| 11 n-AlGaAs | 20 | 6 E17 | Grading |
| 12 n-AlGaAs | 1400 | 6 E17 | N-cladding |
| 13 n-AlGaAs | 20 | 6 E17 | Grading |
| 14 n-GaAs | 300 | 1 E18 | N-contact |
| 15 n-GaAs Sub. | 350 μm | 1-1.5 E18 | Substrate |

UID: unintentionally doped.

## 2. Characterization of the QD Laser and Photoreactor

**Figures S3a-d** show the *LI* curves of QD MLLs with a 3-µm mesa width under different voltages applied to the saturable absorber (SA). Small variations are observed among different devices. The slope efficiency and the current corresponding to the saturation region vary with the applied SA voltage. A noticeable change appears when the SA voltage reaches -3 to -4 V. **Figures S3e-h** show the *LI* curves of devices with a 5-µm mesa width. Compared with the 3-µm devices, the saturation region occurs at a higher current. Nevertheless, tuning the SA voltage produces a similar modulation trend in the *LI* characteristics. These results indicate that the *LI* curve can serve as a tunable nonlinear function for the Ising system. By adjusting the SA voltage, the nonlinearity can be controlled, which provides greater flexibility for solving optimization problems.

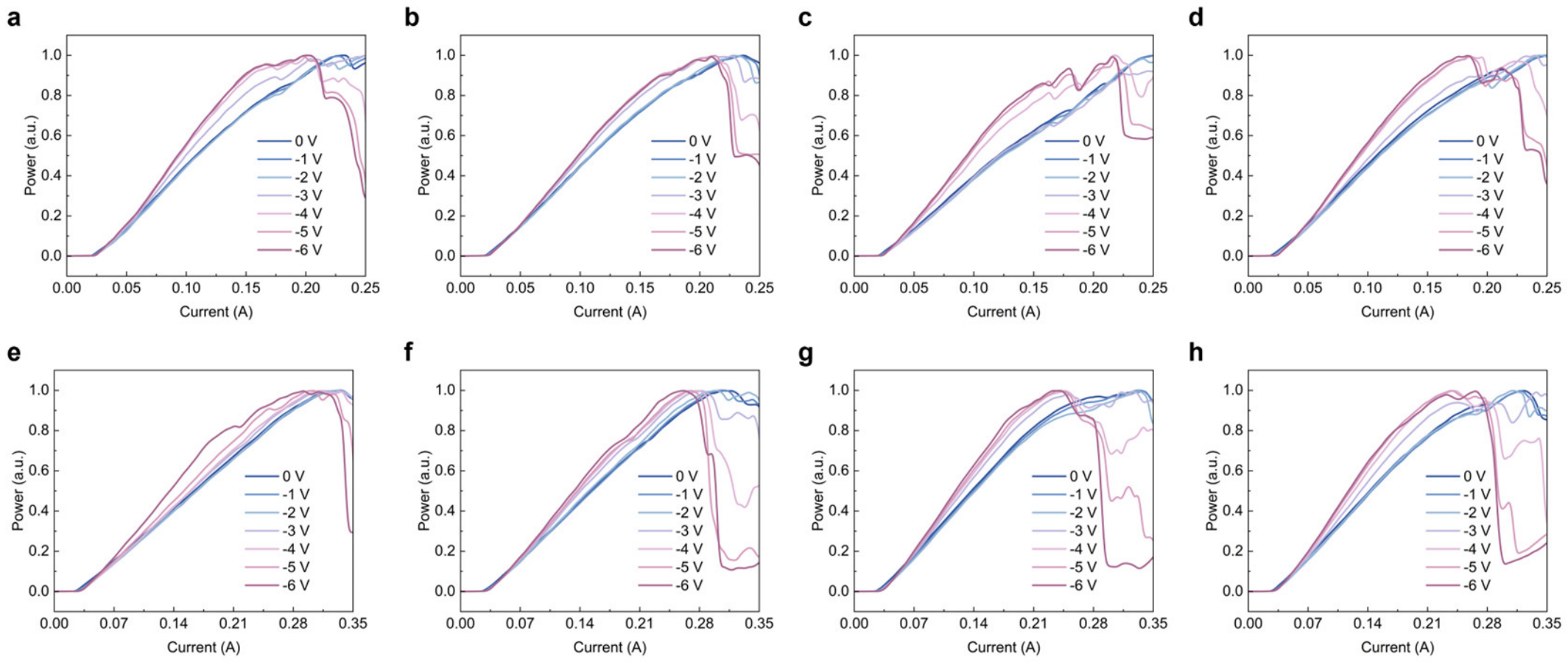

**Fig. S3. a-d,** *LI* characteristics under different saturable absorber bias voltages for a device with a mesa width of 3 µm. **e-h,** *LI* characteristics under different saturable absorber bias voltages for a device with a mesa width of 5 µm.

The electro-optic (EO) responses of the QD lasers and PDs are measured using a vector network analyzer (Keysight, N5227B). **Figure S4a** shows the measured 3-dB EO bandwidths of the four QD lasers, reaching 5.7 GHz. The EO bandwidth of the four PDs is 1.8 GHz, as shown in **Fig. S4b**. The device 3-dB modulation bandwidth is mainly limited by the *RC* time constant. These results indicate the feasibility of GHz-rate spin updates using QD laser-PD systems as the nonlinear elements of the Ising machine. Further device optimization can push the operational bandwidth to even higher frequencies.

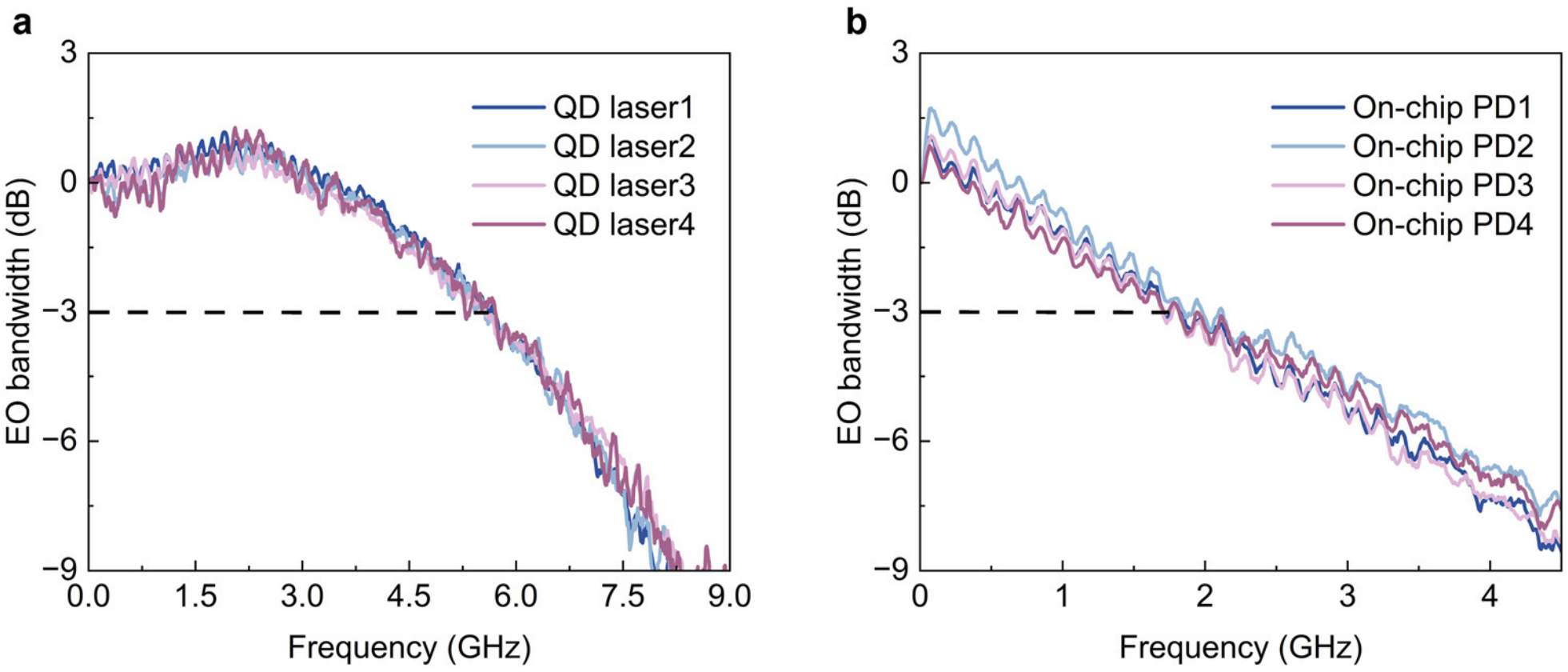

**Fig. S4. a,** EO bandwidth of the fabricated QD lasers. **b,** EO bandwidth of the fabricated on-chip PDs.

## 3. High-Frequency Nonlinear Response of the QD Laser

The nonlinear response of the QD laser was characterized using triangular waveforms generated by an arbitrary waveform generator (AWG) at 300 MHz, 500 MHz, 800 MHz, and 1 GHz (**Fig. S5**). The DC bias was set near the onset of saturation. During one half-cycle, the drive swept the laser across the transition between the approximately linear and saturated regions of its light-current response, producing the nonlinear waveform highlighted by the pink dashed boxes. During the other half-cycle, the drive current decreased below the DC bias, sweeping through the approximately linear region of the light-current response, so that the optical output approximately followed the triangular drive waveform. The nonlinear transition remained observable at 1 GHz, demonstrating that the laser could be driven into saturation at this frequency. Accordingly, 1 GHz was selected as the spin input rate for the high-speed experiments.

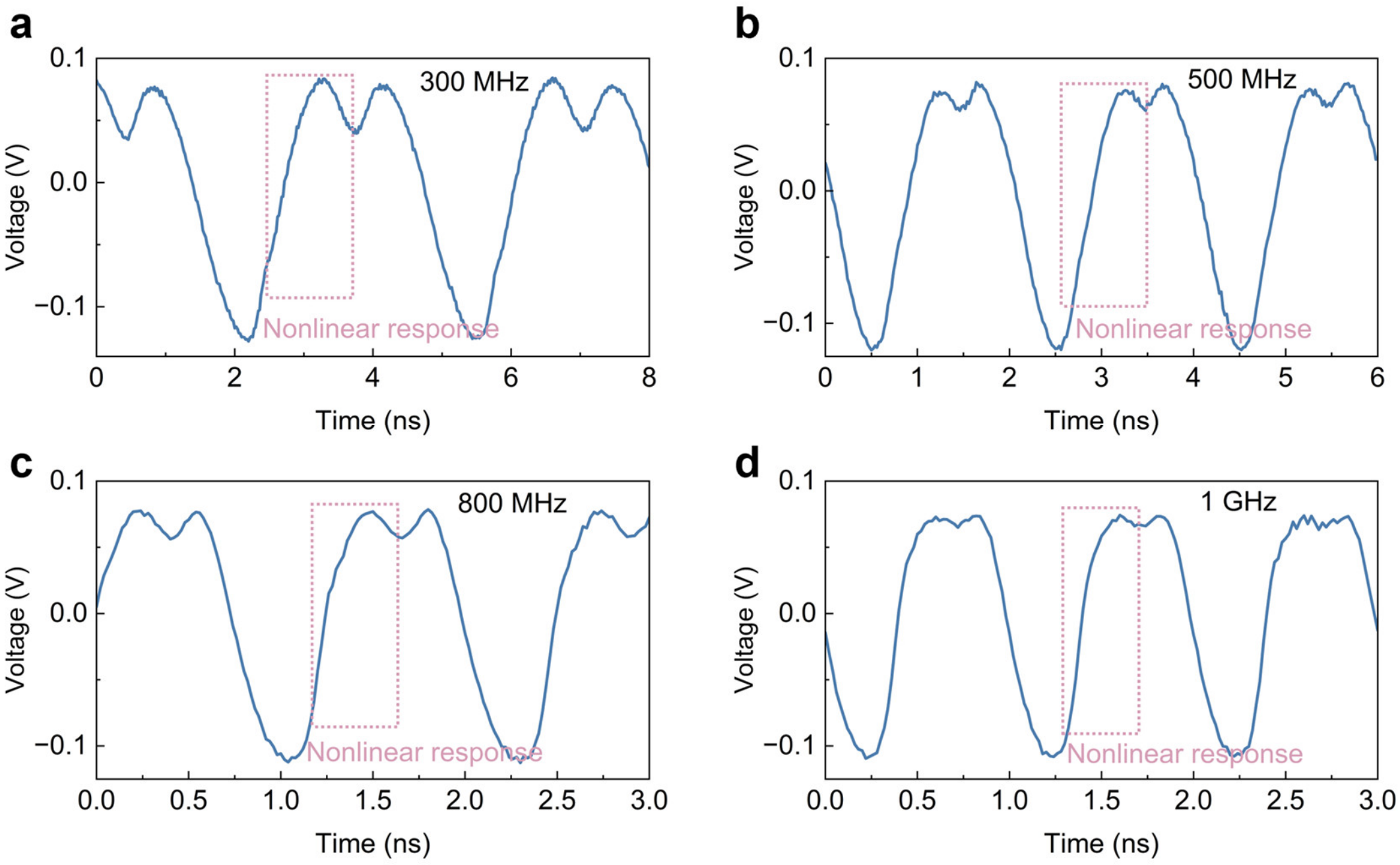

**Fig. S5.** High-speed nonlinear response of the QD laser at different frequencies.

## 4. Algorithmic Framework

Here, we elaborate on the framework introduced in the Methods, which outlines the principle of operation of the QD laser-based PIM. An Ising machine refers to a physical or computational system whose equilibrium states correspond to the minima of the Ising Hamiltonian, given by

$$H = -\frac{1}{2}\sum_{ij} J_{ij}\sigma_i\sigma_j \tag{S1}$$

where $\sigma \in \{-1,+1\}^N$ denotes the spin configuration and $J \in \mathrm{R}^{N \times N}$ represents the symmetric coupling matrix. The objective of the Ising machine is to identify low-energy configurations of this Hamiltonian. Instead of directly operating on binary spins, our architecture evolves continuous spin amplitudes $x \in [-1,1]^N$. Discrete spins are obtained only at readout:

$$\sigma_i = \mathrm{sgn}\,(x_i) \tag{S2}$$

This continuous formulation enables smooth state evolution and improved convergence stability in physical hardware implementations.

At iteration $k$, the current continuous state $x^{(k)}$ is first perturbed by an additive stochastic term

$$s^{(k)} = x^{(k)} + \gamma_k \zeta^{(k)} \tag{S3}$$

where $\zeta^{(k)}$ is a Gaussian noise vector and $\gamma_k$ controls the perturbation amplitude. The intermediate state is then obtained through self-feedback and coupling mixing

$$u^{(k)} = \alpha s^{(k)} + \beta_k J s^{(k)} \tag{S4}$$

$\alpha$ is the self-feedback coefficient and $\beta_k$ is the coupling strength. This stage produces the complete iteration dependency of the intermediate variable $u^{(k)}$ from the previous state $x^{(k)}$. The coupling strength follows a decreasing schedule

$$\beta_k = \frac{\beta_0}{(k+1)^{r_1}} \tag{S5}$$

with $r_1 \in (0,1)$.

In early iterations, larger values of $\beta_k$ amplify interaction effects between spins, accelerating movement across the energy landscape. As iterations progress, the gradual reduction of $\beta_k$ suppresses excessive oscillations and stabilizes the dynamics near low-energy attractors. This annealed coupling strategy prevents divergence while preserving strong collective interaction during the exploration phase.

The stochastic perturbation amplitude follows an independent decay law

$$\gamma_k = \frac{\gamma_0}{(k+1)^{r_2}} \tag{S6}$$

with $r_2 \in (0,1)$.

The perturbation term introduces gradient-like fluctuations in the continuous spin domain. At early stages, relatively large $\gamma_k$ allows the system to escape shallow local minima and traverse multiple energy basins. As $k$ increases, the diminishing noise amplitude reduces random transitions, allowing convergence toward stable low-energy configurations. The joint decay of $\beta_k$ and $\gamma_k$ implements an annealing mechanism in discrete time, balancing stochastic exploration and deterministic stabilization.

The QD laser implements the nonlinear activation that maps the intermediate state $u^{(k)}$ to the next continuous state $x^{(k+1)}$. This mapping is performed element-wise. The magnitude of $u_i^{(k)}$ is clipped and converted into a laser injection current

$$a_i^{(k)} = \min(u_i^{(k)}, 1) \tag{S7}$$

$$I_i^{(k)}=I_{min}+a_i^{(k)}(I_{max}-I_{min}) \tag{S8}$$

The laser output optical power is given by a measured nonlinear transfer function

$$P_i^{(k)}=f_{laser}(I_i^{(k)}) \tag{S9}$$

Using the measured extrema $P_{min}$ and $P_{max}$ over the operating current range $[I_{\text{min}}, I_{\text{max}}]$, the optical power is normalized and mapped to $[-1,1]$ while preserving the sign of $u_i^{(k)}$:

$$b_i^{(k)}=\frac{P_i^{(k)}-P_{min}}{P_{max}-P_{min}} \tag{S10}$$

$$x_i^{(k+1)}=\text{sgn}(u_i^{(k)})(2b_i^{(k)}-1) \tag{S11}$$

The nonlinear activation function implemented in our system is directly derived from the experimentally measured *LI* characteristics of the QD laser. The *LI* curve exhibits a quasi-linear region immediately above threshold, followed by a gain-saturation region in which the slope efficiency gradually decreases due to carrier depletion. To construct a controlled nonlinear mapping for spin evolution, we restrict the injection current to a finite interval $I \in [I_{\text{min}}, I_{\text{max}}]$, where $I_{\text{min}}$ is selected at the onset of the linear region above threshold, $I_{\text{max}}$ corresponds to the upper boundary of the gain-saturation regime. Within this interval, the measured transfer function $P=f_{laser}(I)$ provides a smooth transition from near-linear amplification to progressive saturation. Small input amplitudes therefore operate in the approximately linear region of the *LI* curve, while larger amplitudes are compressed by the intrinsic gain saturation. The optical output power is then normalized to the interval [0, 1] using the extrema of the measured response over $[I_{\text{min}}, I_{\text{max}}]$. To recover bipolar spin amplitudes, the sign of the intermediate state is reintroduced, yielding an odd-symmetric nonlinear activation of the form

$$G(I) = \text{sgn}(u)f_{laser}(I) \tag{S11}$$

The *LI*-based nonlinear activation, together with the controlled stochastic perturbations, establishes a physically grounded stochastic dynamical framework. This integrated physical-stochastic mechanism ensures stable spin bifurcation while maintaining sufficient exploration of the energy landscape, thereby supporting scalable photonic Ising computation.

## 5. Optical Routing

**Figure S6** shows the programmable photonics integrated circuits (PICs), including 50

Mach-Zender modulates (MZMs). Each MZM, as a functional node, has 2 inputs ($q_1$, $q_2$) and 2 outputs ($q_3$, $q_4$). In the MZM unit (node) structure, two constraints must be considered. First, the input and output ports must be located on opposite sides of the node. This requirement excludes configurations such as $q_{n,1}=1, q_{n,2}=1, q_{n,3}=0, q_{n,4}=0$ or $q_{n,1}=0, q_{n,2}=0, q_{n,3}=1, q_{n,4}=1$, which would place both ports on the same side of the device. Second, when multiple routing paths are planned simultaneously, all paths must share the same physical state of each node. Since a given MZM can operate in only one configuration at a time, its state must remain consistent across all planned input-output pairs. Therefore, in multi-input multi-output routing for programmable PICs, a single set of four binary decision variables per path is insufficient, and additional constraints are required to enforce global state consistency. The routing mesh contains 110 routing segments, as shown in **Fig. S6**, and each of the five paths is represented by 110 binary decision variables indicating whether each segment is included in that path. The five paths are optimized jointly, resulting in a total of $5 \times 110 = 550$ binary decision variables. The binary-to-spin transformation $\delta = 2q - 1$ preserves this variable count. Here, $q = 1$ indicates that the corresponding routing segment is occupied by the path, whereas $q = 0$ indicates that it is not. Accordingly, the resulting Ising formulation contains 550 spins, with a coupling matrix $J$ of dimensions $550 \times 550$ and a local-field vector of length 550.

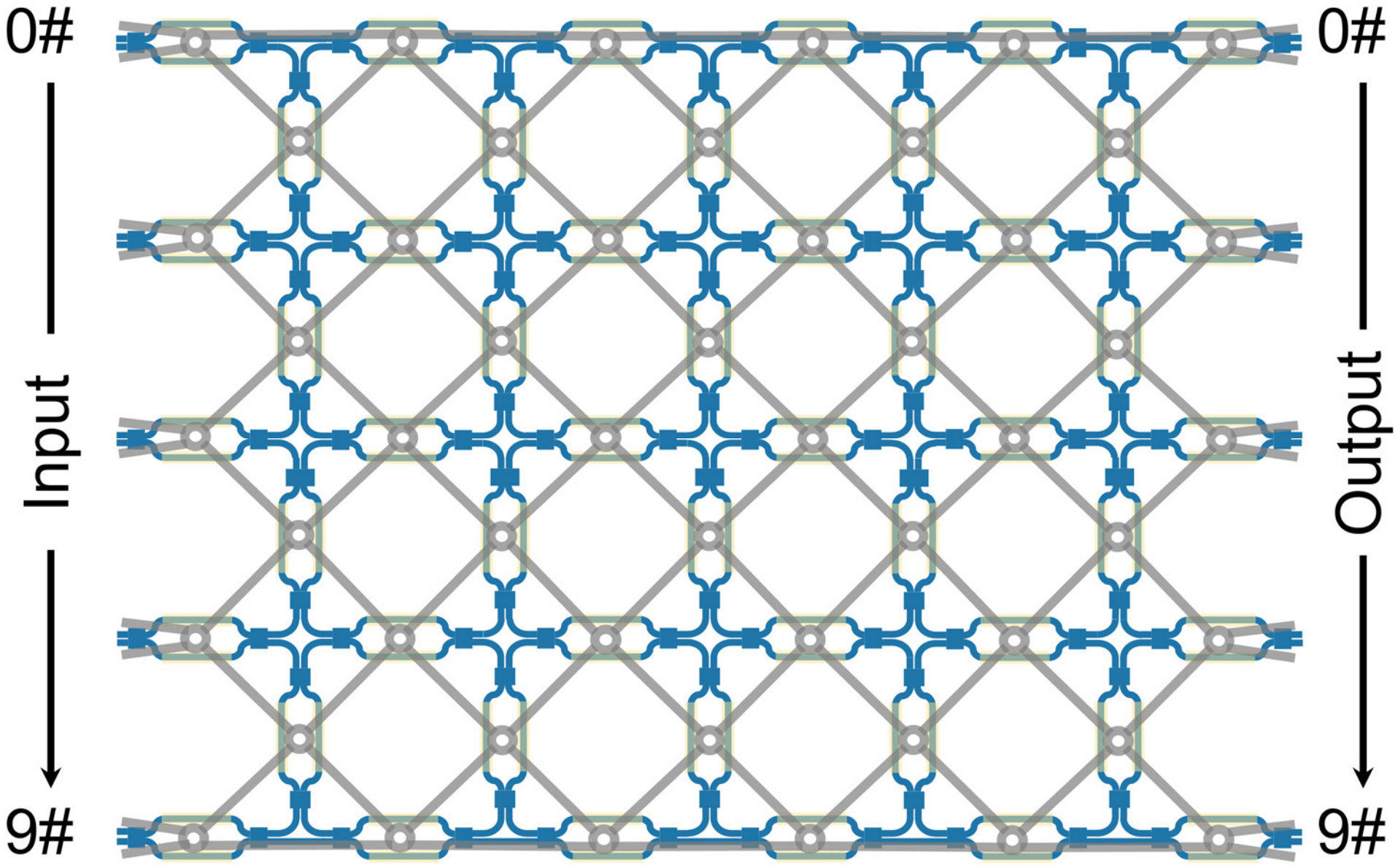

**Fig. S6.** Structure of the programable photonic integrated circuits. Each MZM is emerged as a node.

Here, we have 10 inputs and 10 outputs; the constraint matrix[1] for this unit structure can

be written as follows:

$$F_{unit}=\sum_{n=1,2,\cdots,N}\sum_{k=A,B,C,D,E}(q_{n,1}+q_{n,2}-q_{n,3}-q_{n,4}) \tag{S12}$$

where $N$ is the number of the MZM unit, and $k$ is the number of the decomposition layers. For our network, the five paths are named as $A$, $B$, $C$, $D$, $E$. Then we introduce a constraint function for a shared MZM unit across different paths. $F_{road}$ enforces the constraint that no more than one element in the set $\{A_i, B_i, C_i, D_i, E_i\}$ can take the value 1, where $i$ indexes the ports of the MZM unit. In our design, the mesh includes 110 roads. The constraint function can be expressed as:

$$F_{road}=\sum_{i=1,2,\cdots,110}(A_iB_i+A_iC_i+A_iD_i+\cdots+B_iC_i+B_iD_i+\cdots+D_iE_i) \tag{S13}$$

Next, we should specify the input and output ports. For our 5 paths and the 110 roads, the inputs and outputs of the 5 paths should be defined. Then the constraint function can be expressed as:

$$\begin{aligned}
F_{enter}=&(A_{in}-1)^2+(A_{out}-1)^2+(B_{in}-1)^2+(B_{out}-1)^2+(C_{in}-1)^2+(C_{out}-1)^2+(D_{in}-1)^2+(D_{out}-1)^2\\
&+(E_{in}-1)^2+(E_{out}-1)^2+\sum_{i\notin inA,outA}(A_i+1)^2+\sum_{i\notin inB,outB}(B_i+1)^2+\sum_{i\notin inC,outC}(C_i+1)^2+\\
&+\sum_{i\notin inD,outD}(D_i+1)^2\sum_{i\notin inE,outE}(E_i+1)^2
\end{aligned} \tag{S14}$$

where $F_{enter}$ constrains the binary variables associated with the designated input and output ports to take the value 1. To maintain consistent signal transmission characteristics across all paths, length-balancing constraints are imposed. For the case of five input-output pairs, the uniformity is quantified by evaluating the variance of the selected path lengths. The constraint function is defined as:

$$\begin{aligned}
F_{balance}=&(5\sum_{i=1,2,\cdots,110}A_i-F_{cost})^2+(5\sum_{i=1,2,\cdots,110}B_i-F_{cost})^2+(5\sum_{i=1,2,\cdots,110}C_i-\\
&F_{cost})^2+(5\sum_{i=1,2,\cdots,110}D_i-F_{cost})^2+(5\sum_{i=1,2,\cdots,110}E_i-F_{cost})^2
\end{aligned} \tag{S15}$$

where $F_{cost}$ denotes the shortest-path objective term, given by the summation of all binary decision variables

$$F_{cost}=\sum_{i=1,2,\cdots,110}A_i+\sum_{i=1,2,\cdots,110}B_i+\sum_{i=1,2,\cdots,110}C_i+\sum_{i=1,2,\cdots,110}D_i+\sum_{i=1,2,\cdots,110}E_i \tag{S16}$$

The constraint matrix of the mesh can be written a matrix $F$:

$$F=\alpha_1F_{unit}+\alpha_2F_{road}+\alpha_3F_{enter}+\alpha_4F_{balance}+\alpha_5F_{cost} \tag{S17}$$

where $\alpha_i$ is the weight of each matrix. The initial weights $\alpha_i$ are obtained using the maximum quadratic coefficient (MQC) method[2] once the input and output ports are specified. This method balances the objective and constraint terms, preventing slow convergence due to overly large weights and constraint violations due to insufficient weights. The weights are subsequently refined through iterative optimization. For different input-output configurations, the weights are recalculated. In this solving process, the input ports are defined to 1, 2, 5, 7, 8, and the corresponding output ports are set to 8, 7, 0, 2, 4. The computed weights are $\alpha_1$=60, $\alpha_2$=150, $\alpha_3$=150, $\alpha_4$=1, and $\alpha_5$=5, respectively. Following the formulation of $F$, the problem is expressed in quadratic unconstrained binary optimization (QUBO) form, and the associated coupling matrix is extracted. The corresponding Ising Hamiltonian is implemented on the Ising platform, where the routing configuration is obtained through energy minimization.

## 6. Characterization of the Programmable PICs

**Figure S7a** presents the insertion losses of the grating couplers and multi-mode interference (MMI) splitters. From the measured data, the MMI exhibits a splitting ratio of 3.054 dB at 1310 nm, which is very close to the ideal 3 dB value. Moreover, the splitting ratio remains near 3 dB across the wavelength range of 1290-1330 nm. Based on the measured results, the coupling loss of the grating coupler is estimated to be 4.5 dB. **Figure S7b** shows the performance of the MZM node unit at different voltages. The switching between the “cross” and “bar” states is induced by the phase variation in the MZM arm, which arises from the thermo-optic effect under different applied voltages.

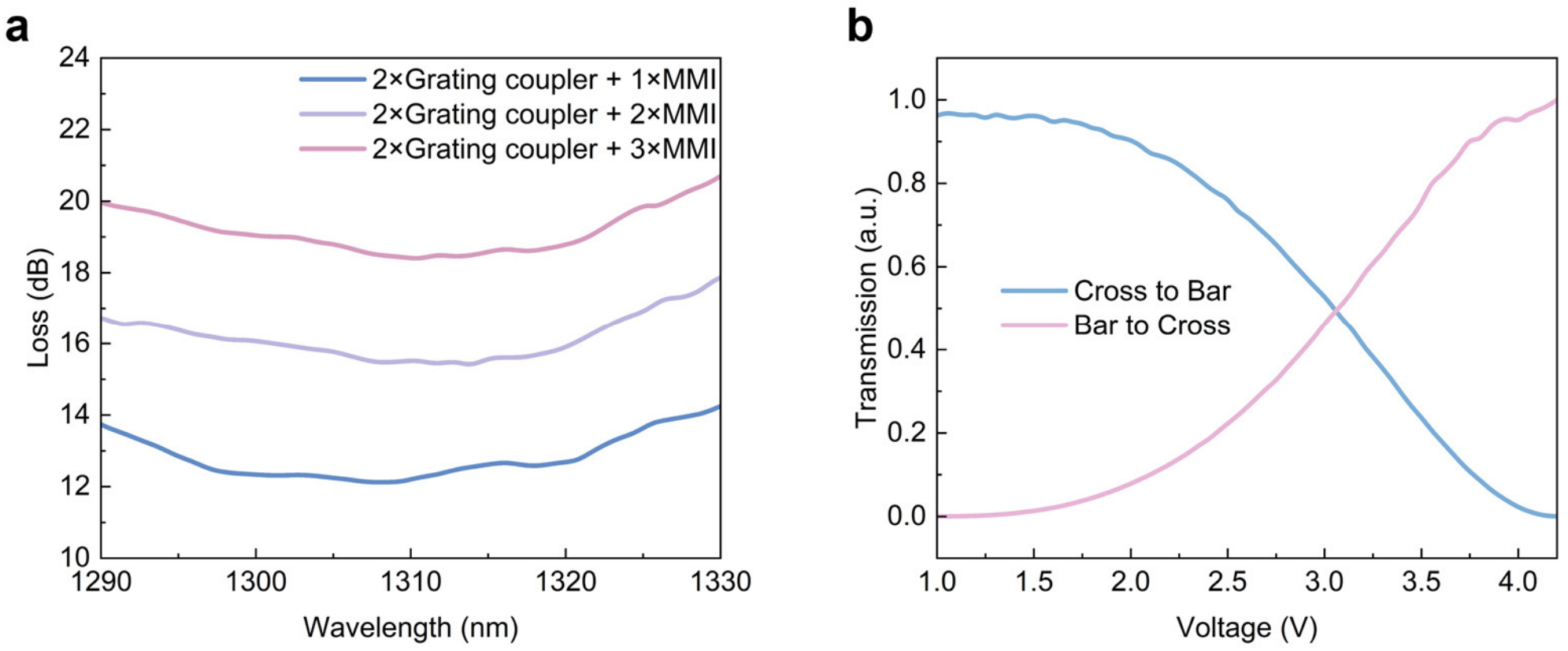

**Fig. S7. a**, Measured results of the grating couplers and MMI splitters. **b**, Transmission performance of a Mach-Zender modulator unit.

**Figure S8a** illustrates the experimental setup in which the QD MLL is fed into the programmable PICs. An optical filter (EXFO, XTM-50) is employed to select a single comb line, which is then injected into the programmable PICs. The spectra measured at the five input ports are presented in **Fig. S8b**. After transmission through the five routing paths, the corresponding output spectra remain highly consistent with the input spectra (**Fig. S8c**), indicating negligible spectral distortion. These results demonstrate that the QD laser can simultaneously function as the nonlinear core of the Ising machine and as an optical source for other photonic applications.

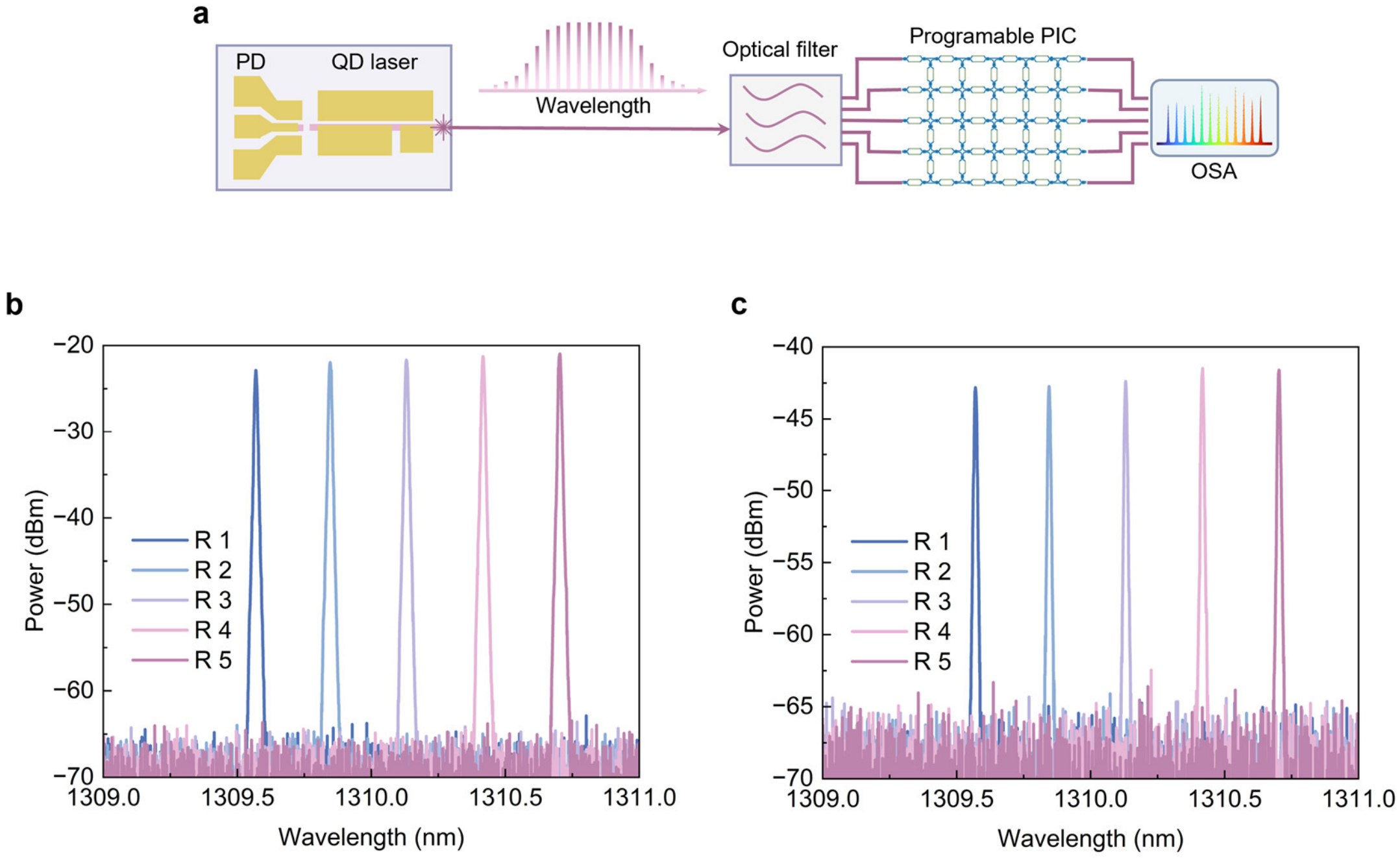

**Fig. S8. a**, Schematic of the setup where the QD laser feeds the programmable PICs. **b**, Spectra fed into the programmable PICs for the five paths, respectively. **c,** Corresponding output spectra from the five paths.

## 7. Problem-Specific Settings of Self-Feedback and Coupling Coefficients

The self-feedback coefficient $\alpha$ and coupling coefficient $\beta$ are closely related to both the nonlinear spin-activation response and the optimization problem being solved. These coefficients also require appropriate adjustment for different nonlinear response curves and noise parameter settings. We therefore use problem-specific parameter settings, which are summarized below.

**Table S2.** Self-feedback coefficient $\alpha$ and coupling coefficient $\beta$ used for different optimization problems.

| **Problem** | $\boldsymbol{\alpha}$ | $\boldsymbol{\beta}$ |
| --- | --- | --- |
| Square lattice | 1.4 | 0.3 |
| G22 | 0.8 | 0.3 |
| G67 | 0.6 | 1.4 |
| Number partitioning | 1.0 | 1.5 |
| Optical routing | 0.8 | 2.0 |